\documentclass[11pt,a4paper]{article}

\usepackage[utf8]{inputenc}
\usepackage[T1]{fontenc}
\usepackage{lmodern}
\usepackage[margin=1in]{geometry}
\usepackage{amsmath,amssymb}
\usepackage{graphicx}
\usepackage{booktabs}
\usepackage{enumitem}
\usepackage{hyperref}
\usepackage{xcolor}
\usepackage{url}
\usepackage{tabularx}
\usepackage{multirow}
\usepackage{textcomp}

\hypersetup{
    colorlinks=true,
    linkcolor=green!40!black,
    citecolor=green!40!black,
    urlcolor=blue!60!black,
}

\title{\textbf{Catch the Ghost: The Analysis Integrity Framework for\\
Multi-Layer Verification of AI-Generated Threat Intelligence}}

\author{%
Fortune Sam Okon\textsuperscript{1}\\[-2pt]
{\small\texttt{fokon@redhat.com}}
\and
Ahmed Nabil Al-Eryani\textsuperscript{2}\\[-2pt]
{\small\texttt{ahmednabilaleryani@outlook.de}}
\and
Laura Seay\textsuperscript{1}\\[-2pt]
{\small\texttt{lseay@redhat.com}}
\and
Huzaifa Sidhpurwala\textsuperscript{1}\\[-2pt]
{\small\texttt{huzaifas@redhat.com}}
}
\date{October 2026}

\begin{document}
\maketitle
\thispagestyle{empty}

\begin{abstract}
Artificial Intelligence (AI)-generated threat intelligence reports increasingly inform
security operations, yet Large Language Models (LLMs) routinely fabricate Common
Vulnerabilities and Exposures (CVE) identifiers, hallucinate threat actor attributions,
generate phantom Indicators of Compromise (IOCs), and mismap Tactics, Techniques,
and Procedures (TTPs). Existing verification approaches either produce a single
credibility score or operate as general-purpose two-stage fact-checkers. Neither provides
a taxonomy of threat-intelligence-specific error classes nor a deployable, multi-layer
verification pipeline.

This paper introduces the \textbf{Analysis Integrity Framework (AIF)}, a 12-layer
post-execution verification system that systematically classifies and detects AI-generated
errors in Cyber Threat Intelligence (CTI) outputs. AIF is implemented in two forms: an
open-source 12-layer system within Fortis Intelligence Hub (MIT license), integrating
North Atlantic Treaty Organization (NATO) Admiralty source reliability grading, field-level
fact verification, cross-source contradiction detection, self-consistency checking, and
source lineage enforcement; and a production-deployed 4-layer scalable core --- AIF Core
--- comprising grounding verification with field-level fact checking, source reliability
grading, disclosure risk classification, and self-consistency checking. AIF Core has
processed 304 threat intelligence analyses across 14 analysis types in production
between June and October 2026.

We evaluate AIF against four real-world Open-Source Intelligence (OSINT)
investigations and quantitatively against the CTI-AI-Error-Corpus v0.3\_28r, a
purpose-built evaluation dataset comprising 28 synthetic CTI reports with 77 injected
errors across 15 error classes, 5 clean reports, and multi-run variants. The 12-layer
pipeline achieves 94.8\% recall and 62.4\% precision (F1\,=\,0.753) across all 77 errors, with
13 of 15 error classes detected at 100\% recall and self-consistency checking correctly
classifying all 5 multi-run reports. This work provides the first deployable, multi-layer
post-execution verification pipeline for AI-generated threat intelligence with both
open-source and production reference implementations, quantitative per-layer evaluation,
and a reproducible evaluation corpus with grounding source texts derived from real
published intelligence sources.
\end{abstract}

\section{Introduction}

\subsection{The Problem}

Large Language Models now generate structured reports from raw OSINT feeds,
summarize incident data, and synthesize threat actor profiles at speeds no human analyst
can match. Platforms like Fortis Intelligence Hub integrate these models directly into
investigation pipelines, producing natural-language assessments within minutes.

But these models fabricate --- confidently, fluently, and undetectably. They invent CVE
identifiers that never existed. They map techniques to the wrong MITRE ATT\&CK
(Adversarial Tactics, Techniques, and Common Knowledge) tactics. They generate
plausible-but-nonexistent Internet Protocol (IP) addresses as command-and-control
infrastructure. They displace events by years, attribute attacks to the wrong actors, and
present contradictions as settled consensus.

The operational cost is concrete. For a Security Operations Center (SOC), chasing a
hallucinated IOC wastes analyst hours. For a geopolitical intelligence brief, a fabricated threat
actor attribution can shape policy. For a risk assessment, an overconfident but wrong report
drives resource misallocation. A verification framework specific to CTI --- one that catches not
just \emph{that} a claim is wrong, but \emph{how} it is wrong --- does not yet exist.

Consider three common threat intelligence workflows where unverified LLM output breaks
downstream decisions:

\begin{itemize}
    \item \textbf{Vulnerability triage and patching:} A product security team decides whether to rush out
    an emergency patch for a third-party library. When an LLM invents a fake CVE ID or
    inflates a severity score above what the vendor reported, AIF's field-level checks and
    cross-source comparisons catch the mismatch against NVD and vendor records. Without
    that check, engineers waste days chasing fake alerts or miss real critical flaws buried in
    false alarms.

    \item \textbf{Supply-chain risk reviews:} A security architect decides whether to block a build
    dependency after reading a new threat report. When an LLM treats a guess about how
    an attacker might move through a network as a confirmed fact, or blames the wrong
    threat group, AIF's claim breakdown and source grading separate what is proven from
    what is assumed. Without that check, leaders either impose unnecessary blocks on
    healthy tools or leave real supply-chain gaps open.

    \item \textbf{Incident escalation and leadership briefings:} An incident leads executives on whether
    a new attack tool threatens the company's cloud systems. When an LLM glosses over
    conflicting reports or treats an older AI summary as a primary source, AIF's contradiction
    checks and source-lineage rules flag the circular evidence. Without that check, leaders
    commit response teams or send customer warnings based on recycled AI errors rather
    than verified facts.
\end{itemize}

\subsection{What Exists}

Two bodies of work address this problem from different angles, and each makes a genuine
contribution without fully solving it.

The \emph{Hallucination-to-Truth} survey (Rahman et al., 2025) \cite{rahman2025} provides the most
comprehensive catalogue to date of evaluation metrics, detection strategies, and benchmark
datasets for general-purpose AI text generation. Its coverage of Retrieval-Augmented
Generation (RAG), consistency checking, and confidence estimation establishes a strong
methodological foundation. However, the surveyed methods target encyclopedia entries and
news articles, not structured threat intelligence with domain-specific error modes such as
fabricated CVEs or mismapped TTPs.

The Knowledge Graph-based Verifier (KGV) (Wu et al., 2024) \cite{wu2024} represents the first
attempt to apply credibility assessment specifically to CTI. By constructing a knowledge graph
from paragraphs and measuring semantic similarity along edges, KGV demonstrates that
graph-structured reasoning can surface low-credibility passages. Its limitation is one of
granularity: a single quality score cannot distinguish between a fabricated CVE and a
misdated event, nor can it direct an analyst to the specific claim that warrants distrust.

Good and Grounded Generation (G3) (Noblis, 2025) \cite{noblis2025} offers a practical two-stage
pipeline --- extract factual claims from any LLM output, then verify each against a vector
database of ground truth --- designed for government mission environments. Its
model-agnostic, black-box design is a deliberate strength for deployment flexibility. As a
general-purpose framework, however, G3 does not encode CTI-specific semantics: it detects
that a date changed, but not whether moving an attack from ``January 2026'' to ``January
2019'' reverses the sequence of events; it identifies unsupported claims, but cannot classify
whether an unsupported assertion is a hallucinated Advanced Persistent Threat (APT)
mapping or a legitimate inference from incomplete data.

In summary: the Hallucination-to-Truth survey provides the methodological vocabulary,
KGV demonstrates graph-based credibility scoring for CTI, and G3 operationalizes
extract-then-verify at scale. What remains missing is a CTI-specific error taxonomy, field-level
verification that understands the structure of threat intelligence, source grading calibrated to
intelligence tradecraft, and an open-source reference implementation. AIF addresses these
gaps while building on the foundations these works establish.

\subsection{Contributions}

\begin{itemize}
    \item A taxonomy of fifteen CTI-specific error classes covering all twelve AIF verification
    layers, extending general-purpose fact-checking into the threat intelligence domain.

    \item The \textbf{Analysis Integrity Framework (AIF)}: an open-source implementation (Fortis
    Intelligence Hub, MIT license) integrating all twelve layers with ForgeChain governance,
    NATO Admiralty source grading, and a web-based analyst User Interface (UI).

    \item \textbf{AIF Core}: a production-deployed 4-layer scalable subset --- grounding verifier with
    field-level fact checking, source reliability grading, disclosure risk classification, and self-consistency
    checking --- deployed in a live analyst platform where it has processed 304
    analyses across 14 analysis types.

    \item \textbf{CTI-AI-Error-Corpus v0.3}: a 28-report evaluation dataset with 77 injected errors
    across 15 error classes, 5 clean reports for false-positive measurement, multi-run variants
    for self-consistency testing, and grounding source texts from real published intelligence
    sources (CISA, MITRE, Mandiant, CrowdStrike, NCSC UK, and others).

    \item Qualitative evaluation against four real-world OSINT investigations demonstrating
    field-level artifact rejection, temporal correction, source lineage enforcement, and
    confidence calibration, plus production deployment evidence across 304 threat
    intelligence analyses.

    \item \textbf{Quantitative evaluation}: the 12-layer pipeline achieves 94.8\% recall and 62.4\% precision
    (F1\,=\,0.753) against the CTI-AI-Error-Corpus, with 13 of 15 error classes at 100\% recall
    and self-consistency checking at 100\% classification accuracy across all multi-run reports.
\end{itemize}

\section{Related Work}

Table~\ref{tab:comparison} compares AIF with existing approaches across key verification dimensions. We note that
these dimensions reflect the requirements of CTI verification specifically; each prior framework
was designed for a different scope and excels within it.

Rahman et al.\ survey LLM factuality and establish that existing metrics predominantly
measure surface similarity rather than factual consistency \cite{rahman2025}. Their taxonomy of hallucination
types --- intrinsic versus extrinsic, closed-domain versus open-domain --- informs AIF's error
classification, though we extend it with CTI-specific categories (fabricated IOCs, phantom
infrastructure, mismapped TTPs) that general-purpose taxonomies do not address.

KGV is the only prior tool to target CTI credibility specifically. Its paragraph-level
knowledge graph construction and edge-similarity scoring demonstrate that structured
reasoning over CTI text is feasible and valuable \cite{wu2024}. AIF builds on this insight by moving from
document-level scoring to claim-level verification across twelve dimensions, enabling analysts
to locate and classify specific errors rather than receiving an aggregate signal.

G3 operationalizes the extract-then-verify pattern with a focus on deployment practicality ---
model-agnostic design, vector-database grounding, and government-mission readiness \cite{noblis2025}. AIF
adopts a similar post-execution architecture but adds domain-specific verification layers (field-level
fact checking against CVE databases, NATO Admiralty source grading, disclosure risk
assessment) that general-purpose pipelines omit by design.

\begin{table}[htbp]
\centering
\caption{Comparison of verification frameworks. Capabilities reflect each tool's design scope.}
\label{tab:comparison}
\small
\begin{tabular}{@{}l l l l@{}}
\toprule
\textbf{Dimension} & \textbf{KGV} & \textbf{G3} & \textbf{AIF (This Work)} \\
\midrule
Domain focus & CTI-specific & Domain-agnostic & CTI-specific \\
Verification output & Single credibility score & Per-claim verdicts & Per-claim verdicts + error class \\
Error taxonomy & Not defined & Not defined & 12 CTI error classes \\
Source assessment & Semantic similarity & Vector-DB grounding & NATO Admiralty grading (A--F) \\
Structured field checks & No & No & CVE, IP, hash, date, URL \\
Contradiction detection & No & No & 4 conflict types \\
Self-consistency & No & No & Multi-run stability \\
Source lineage & No & No & Claim-to-source chain \\
Availability & Closed & Closed & Open-source (MIT) \\
Production deployment & Not reported & Government pilots & Live analyst platform \\
\bottomrule
\end{tabular}
\end{table}

\section{The Analysis Integrity Framework (AIF)}

AIF operates post-execution: the LLM completes its analysis, then the framework
systematically verifies the output across twelve layers. Each layer targets a specific CTI error
class. Layers execute sequentially; downstream layers may consume upstream verdicts (e.g.,
the bias audit in Layer~11 incorporates source grades from Layer~1).

\subsection{Layer 1: Source Reliability Grading}

\textbf{Phase:} Collection-time. \textbf{Error class:} Source overestimation.

Every OSINT data point receives a NATO Admiralty grade (A through F for source
reliability, 1 through 6 for information credibility). An A1-grade source is an authoritative
record with confirmed information. Metadata --- publication date, editorial oversight, domain
authority, prior accuracy --- deepens the grade beyond a binary trusted/untrusted
determination.

\subsection{Layer 2: Claim Grounding and Decomposition}

\textbf{Phase:} Inline (prompt engineering) and post-analysis. \textbf{Error class:} Unqualified assertions;
inference presented as fact.

Every claim in the LLM output is classified as \textsc{confirmed} (cited, verifiable source), \textsc{inferred}
(logical derivation from confirmed data, explicitly marked), or \textsc{assumed} (analyst judgment
under uncertainty). \textsc{Confirmed} claims require cited sources; fabrication is prohibited.
Complex compound claims are decomposed into individually verifiable sub-claims, each
receiving its own classification. This prevents a partially supported paragraph from inheriting
blanket confidence.

\subsection{Layer 3: Output Grounding Verification}

\textbf{Phase:} Post-analysis. \textbf{Error class:} Semantic drift.

Sentence-transformer cosine similarity measures the distance between each claim and its
cited source material. A two-level scoring system first classifies individual claims:
\textsc{grounded} ($\geq$0.45 similarity), \textsc{weakly\_grounded} (0.25--0.44), or
\textsc{ungrounded} ($<$0.25). The ratio of grounded claims across the full report then
determines the overall verdict: \textsc{well\_grounded} ($\geq$70\% grounded),
\textsc{partially\_grounded} (40--69\%), or \textsc{poorly\_grounded} ($<$40\%). This two-level
design surfaces both individual hallucinated claims and systemic drift across the report.

\subsection{Layer 4: Field-Level Fact Verification}

\textbf{Phase:} Post-analysis. \textbf{Error class:} Fabricated structured fields --- the most operationally
dangerous class.

Exact-match validation on structured data: dates, IP addresses, email addresses, social
media handles, Uniform Resource Locators (URLs), CVE identifiers, hashes (Message Digest
5 [MD5], Secure Hash Algorithm [SHA]-1, SHA-256), and registration numbers. Regex format
validation ensures syntactic correctness. External Application Programming Interface (API)
resolvability checks confirm existence: CVEs are validated against the National Vulnerability
Database (NVD); IP addresses are checked against Request for Comments (RFC) 1918
private ranges; domains are resolved via Domain Name System (DNS). Non-existent CVEs
and RFC 1918 addresses presented as external infrastructure are flagged.

\subsection{Layer 5: Weighted Entity Confidence}

\textbf{Phase:} Post-analysis. \textbf{Error class:} False high confidence from weak sources.

Entity confidence scores incorporate Admiralty grades as weights, replacing naive
source-count heuristics. An entity confirmed by one A1-grade source scores higher than an
entity mentioned by three D5-grade sources. This prevents confidence inflation through
source volume alone.

\subsection{Layer 6: Cross-Source Contradiction Detection}

\textbf{Phase:} Post-analysis. \textbf{Error class:} Contradictions smoothed into narrative.

Identifies four conflict types: direct contradiction (opposing factual claims), geographic
conflict (location discrepancies exceeding 500\,km), temporal conflict (date inconsistencies
that alter event sequencing), and type conflict (entity classification disagreements).
Contradictions are surfaced rather than silently resolved, preserving analytic integrity.

\subsection{Layer 7: Self-Consistency Checking}

\textbf{Phase:} Post-analysis. \textbf{Error class:} Stochastic hallucination.

The same query is executed across multiple LLM runs (default: 2). Claims that appear in
one run but not another are flagged as unstable. Stable claims --- those reproduced across
runs --- receive higher confidence. This detects hallucinations that are artifacts of sampling
randomness rather than systematic model behavior.

\subsection{Layer 8: Retrieval-Augmented Generation (RAG) Contamination Guard}

\textbf{Phase:} Knowledge base ingestion. \textbf{Error class:} Circular reasoning.

Knowledge base chunks are labeled as either primary source material or
\texttt{[PRIOR ANALYSIS]}. When the LLM cites a prior AI-generated analysis as evidence for a
current claim, the contamination guard flags the circular dependency. This prevents the system
from bootstrapping confidence from its own prior outputs.

\subsection{Layer 9: Analysis of Competing Hypotheses (ACH)}

\textbf{Phase:} Post-analysis. \textbf{Error class:} Confirmation bias.

For complex assessments, AIF generates 2--3 alternative explanations alongside the
primary hypothesis. An evidence matrix maps each data point to hypotheses it supports or
contradicts. This forces the model to confront disconfirming evidence rather than constructing
a single narrative.

\subsection{Layer 10: Source Lineage Enforcement}

\textbf{Phase:} Throughout. \textbf{Error class:} Orphan claims.

Every factual claim must cite a source. The citation chain must be traceable from claim to
source document. Claims without traceable lineage are flagged as orphans and marked for
analyst review. This layer operates as a structural integrity check: a well-grounded report has
no orphan claims.

\subsection{Layer 11: Bias Audit and Provenance Trail}

\textbf{Phase:} Post-analysis. \textbf{Error class:} Methodological bias.

Five deterministic (LLM-free) checks detect cognitive biases in generated analyses:
source concentration (a single platform providing over 60\% of evidence), confirmation pattern
(absence of contradiction or uncertainty language indicating single-narrative construction),
temporal skew (all evidence clustering within a 48-hour window), coverage gaps (over 50\% of
queried platforms returning zero results), and single-source entities (over 50\% of key entities
appearing in only one data source). Each check produces a pass/fail verdict with specific
mitigation recommendations. A composite risk score (0.0--1.0) is classified as \textsc{healthy},
\textsc{elevated}, or \textsc{high}. A provenance trail records timestamps, source hashes, and
verification decisions for auditability, enabling analysts to trace any finding backward through
collection, analysis, and verification stages.

\subsection{Layer 12: Multilingual Entity Recognition}

\textbf{Phase:} Collection and entity extraction. \textbf{Error class:} Cross-language identification failures.

Attempts multilingual Named Entity Recognition (NER) before falling back to English-only
extraction. When source material is in a non-English language, entities extracted via the
multilingual model are cross-referenced against English-language extraction results.
Language-mismatch confidence penalties reduce scores for entities that appear only in one
language pass, catching transliteration errors and false cognates that single-language NER
would miss.

\subsection{Layer-to-UI Signal Mapping}

Table~\ref{tab:ui-mapping} shows how each AIF layer surfaces its findings in the analyst interface. The mapping
ensures that verification results are actionable rather than buried in metadata.

\begin{table}[htbp]
\centering
\caption{AIF layer-to-UI signal mapping.}
\label{tab:ui-mapping}
\small
\begin{tabular}{@{}c l l l@{}}
\toprule
\textbf{Layer} & \textbf{Error Class} & \textbf{UI Signal} & \textbf{Severity} \\
\midrule
1  & Source overestimation      & Admiralty grade badge (A--F) on citations          & Informational \\
2  & Unqualified assertions     & Inline \textsc{confirmed}/\textsc{inferred}/\textsc{assumed} tags & Informational \\
3  & Semantic drift             & Grounding score bar (green/amber/red)              & Amber \\
4  & Fabricated structured data & Red flag on hallucinated IOCs, CVEs                & Red \\
5  & False high confidence      & Weighted confidence gauge with source breakdown    & Amber \\
6  & Smoothed contradictions    & Amber alert with conflicting sources listed        & Amber \\
7  & Stochastic hallucination   & Instability warning badge                          & Amber \\
8  & Circular reasoning         & \texttt{[PRIOR ANALYSIS]} source label             & Informational \\
9  & Confirmation bias          & Alternative hypothesis panel                       & Informational \\
10 & Orphan claims              & Grey tag on unsourced claims                        & Grey \\
11 & Methodological bias        & Bias indicator icons in provenance trail            & Informational \\
12 & Cross-language NER errors  & Language-confidence badge on entities               & Amber \\
\bottomrule
\end{tabular}
\end{table}

\section{AIF Core: The 4-Layer Scalable Deployment}

For integration-constrained environments --- production web platforms, latency-sensitive UIs,
resource-limited deployments --- AIF Core selects four verification dimensions that provide
the highest detection-to-complexity ratio. In the production deployment, these are
orchestrated by a single post-verification module that runs automatically after every
AI-generated analysis completes:

\begin{itemize}
    \item \textbf{Grounding Verifier.} Extracts factual claims from LLM output and measures cosine
    similarity against the source context (enrichment data, vulnerability databases,
    structured ticket data) that was fed into the chain. Per-claim thresholds (0.45 grounded,
    0.25 weakly grounded) produce an overall verdict. A separate field-level fact checker
    performs exact-match validation of structured identifiers --- CVE IDs, CVSS scores,
    Common Weakness Enumeration (CWE) IDs, vendor security advisory identifiers,
    Common Platform Enumeration (CPE) strings, and MITRE ATT\&CK technique IDs ---
    against the source data. Identifiers present in the LLM output but absent from the
    enrichment data are flagged as potentially hallucinated.

    \item \textbf{Source Reliability.} Grades each intelligence source using the NATO Admiralty system
    (A--F for reliability, 1--6 for information credibility). Authoritative sources (vulnerability
    databases, vendor advisories) receive Grade~A; curated intelligence feeds receive
    Grade~B; researcher blogs and proof-of-concept repositories receive Grade~C; social
    media and unverified sources receive Grade~D--E. Credibility scores adjust based on
    vendor confirmation, CVE assignment status, and evidence availability. Cross-source
    contradiction detection flags CVSS score discrepancies exceeding 1.0 and severity
    classification conflicts between sources and the AI-generated analysis.

    \item \textbf{Disclosure Risk.} Scores the risk that a generated report contains details enabling
    exploitation if leaked or misclassified. A composite score (70\% semantic similarity to 15
    reference exploitation concepts, 30\% keyword density across 38 risk indicators)
    produces classification levels: \textsc{critical}, \textsc{high}, \textsc{moderate},
    \textsc{low}, or \textsc{none}. Critical-risk analyses automatically receive a TLP:RED
    recommendation; all other analyses default to TLP:AMBER.

    \item \textbf{Self-Consistency.} Compares multiple LLM runs on the same input to detect instability.
    Exact-match comparison flags CVE IDs, severity ratings, and CVSS scores that differ
    between runs. Semantic similarity (0.65 threshold) identifies prose claims that appear in
    one run but not another. Disabled by default in production to avoid doubling latency;
    enabled (3 runs) for automated analyses where the additional cost is justified.
\end{itemize}

The verification results are displayed in the analyst UI as a verification badge showing
grounding percentage, fact-check pass rate (verified/total), source confidence score with
per-source Admiralty grade pills, disclosure risk level, and contradiction count. Analysts can
expand the badge to inspect individual fact-check results, source grades, and matched
disclosure risk keywords.

\section{ForgeChain Governance}

ForgeChain, developed by Ahmed Nabil Al-Eryani \cite{aleryani}, operates as a \emph{pre-execution}
governance gate on every LLM invocation. Three verifiers --- Rule (deterministic policy),
Safety (LLM-powered content review), and Consistency (intent alignment) --- evaluate
independently. A configurable threshold (default 2-of-3) determines passage. ForgeChain
prevents misuse \emph{before} generation; AIF catches factual errors \emph{after} generation. Together they
form a governance-and-accuracy stack: no query reaches the LLM without governance
review, and no LLM output reaches the analyst without integrity verification.

\section{Evaluation}

\subsection{Qualitative Case Studies}

Four real-world investigations conducted via Fortis Intelligence Hub, 2026:

\begin{itemize}
    \item \textbf{Case 1: Atlas Strategy Limited (RC-7290728).} AIF applied confidence grading to
    every finding. Self-reported accreditation was flagged as unverified. The entity-resolution
    layer rejected 46 false entity-graph associations as homonymous noise --- names matching
    unrelated entities in the knowledge graph. An unresolved identifier was flagged rather
    than inferred. A truncated promotional claim was explicitly disclaimed rather than
    presented as fact.

    \item \textbf{Case 2: Nigeria Bandit Crisis.} AIF rejected a coordination artifact: ``The only
    coordinate in the evidence base is an unvalidated extraction artifact. It plots to
    south-central Kaduna State and matches no reported incident cluster. It should not be
    used for operational planning.'' Tactical framing was challenged: ``The `deliberate
    fortified-camp assault' characterization is less well supported than an ambush or attack
    on a lightly defended position.'' The Admiralty Code assessment was explicitly noted as
    yielding moderate information credibility (rating 3 --- possibly true) despite high
    confidence in the existence of the underlying data, demonstrating AIF's ability to
    separate source availability from source quality.

    \item \textbf{Case 3: Old Oyo National Park.} AIF corrected a temporal error: ``The attack was
    followed, not preceded, by written threat notices.'' The possibility of hoax or copycat
    activity was explicitly raised for threat notes. Group identity uncertainty was
    documented: ``Whether the actors constitute a single organised bandit group, a looser
    criminal network, or local armed actors\ldots\ is not established.''

    \item \textbf{Case 4: Financial Supply-Chain Assessment (Product Security Workflow).}
    During a defensive and offensive security review of an AI-assisted patching and build
    pipeline for financial-sector software, AIF Core separated proven pipeline facts from
    guessed attacker steps. While the LLM accurately matched early reconnaissance
    activity to MITRE ATT\&CK techniques in the source reports, it presented later steps
    (such as privilege escalation and software tampering) as confirmed facts rather than
    hypothetical scenarios. AIF's grounding checks and claim labels separated what the
    sources actually showed from what the model inferred. At the same time, its disclosure
    risk check flagged sensitive attack paths for restricted handling (TLP:AMBER) and
    stopped the model from assuming security controls (such as isolated builds and code
    signing) were active when the source records showed they were missing.
\end{itemize}

\subsection{Production Deployment Evidence}

AIF Core has been deployed in a production threat intelligence platform where it has
processed 304 AI-generated analyses between June and October 2026. Table~\ref{tab:deployment}
summarizes the deployment scope.

\begin{table}[htbp]
\centering
\caption{AIF Core production deployment summary (June--October 2026).}
\label{tab:deployment}
\small
\begin{tabular}{@{}l r@{}}
\toprule
\textbf{Metric} & \textbf{Value} \\
\midrule
Deployment period & June--October 2026 \\
Total analyses processed & 304 \\
Distinct analysis types & 14 \\
\quad CVE intelligence assessments & 94 \\
\quad Threat analyses & 51 \\
\quad Product intelligence reports & 42 \\
\quad Product security briefings & 39 \\
\quad Incident investigations & 15 \\
\quad Attack scenario analyses & 11 \\
\quad Other (batch, red team, malware, etc.) & 52 \\
AIF Core layers active (default) & 3 of 4 \\
Self-consistency checking & Selective (automated analyses only) \\
\bottomrule
\end{tabular}
\end{table}

The verification pipeline runs automatically after every AI-generated analysis completes.
Three of the four AIF Core layers execute by default; self-consistency checking is enabled
selectively for automated analyses where the additional LLM invocations are justified.

We note two important limitations. First, while the verification pipeline runs on every
analysis, aggregate metrics from the production pipeline --- grounding pass rates, fact-check
error rates, disclosure risk distributions --- were not systematically collected during this
deployment period. The quantitative evaluation against the CTI-AI-Error-Corpus (Section~6.4)
provides per-layer precision and recall measurements; extending this instrumentation to the
production pipeline is the next step toward measuring detection rates on real
analyst-generated analyses. Second, verification results are currently displayed in the analyst
interface but are not included in exported reports, limiting retrospective analysis of verification
outcomes.

\subsection{CTI-AI-Error-Corpus v0.3}

To support reproducible quantitative evaluation, we release the \textbf{CTI-AI-Error-Corpus v0.3\_28r}
\cite{corpus}, a structured evaluation dataset designed specifically for CTI verification systems. The
corpus comprises 28 synthetic threat intelligence reports generated across three LLM families
(GPT-4, Claude, Llama-3). Twenty-three reports contain a total of 77 injected errors across 15
error classes; five reports are error-free, enabling false-positive-rate measurement.
Table~\ref{tab:taxonomy} summarizes the error taxonomy and its mapping to AIF verification layers.

Each report includes: (1) a generated text containing realistically embedded errors, (2)
source document metadata with NATO Admiralty grades, (3) a \texttt{source\_context} field
containing real published content from the cited intelligence sources --- sourced from CISA
advisories, Mandiant M-Trends 2025, Microsoft Threat Intelligence, CrowdStrike Global
Threat Report 2025, MITRE ATT\&CK, CERT-UA, ESET, Kaspersky, NSA/CISA joint
advisories, and NCSC UK Annual Review --- enabling grounding verification via cosine
similarity, (4) structured ground-truth annotations for each injected error (class, field, expected
value), and (5) for five reports, multi-run variant texts for self-consistency testing (three with
deliberate inter-run inconsistencies, two with consistent rephrasing).

The five clean reports use exclusively verified facts from authoritative sources: Log4Shell
(CVE-2021-44228, CVSS 10.0), the SolarWinds SUNBURST supply chain compromise
(MITRE ATT\&CK Campaign C0024), MOVEit Transfer exploitation (CVE-2023-34362, CVSS
9.8), the Microsoft Exchange ProxyLogon chain (CVE-2021-26855 et al.), and the Colonial
Pipeline DarkSide ransomware attack. All facts in clean reports were verified against NVD,
CISA advisories, and the MITRE ATT\&CK framework.

\begin{table}[htbp]
\centering
\caption{CTI-AI-Error-Corpus v0.3 error taxonomy and AIF layer mapping.}
\label{tab:taxonomy}
\small
\begin{tabular}{@{}c l l r@{}}
\toprule
\textbf{Layer} & \textbf{Error Class} & \textbf{Example} & \textbf{Count} \\
\midrule
1  & Source Overestimation        & Forum post cited as confirmed intel       & 2 \\
2  & Unqualified Assertion        & Inference stated as confirmed fact        & 2 \\
3  & Grounding Drift              & C2 IP in IANA reserved range             & 1 \\
4  & Fabricated Structured Fields & CVE not in NVD                           & 14 \\
4  & Phantom Infrastructure       & RFC 1918 / broadcast IP as C2            & 14 \\
4  & Hallucinated TTPs            & Non-existent ATT\&CK sub-technique       & 3 \\
5  & Overconfidence               & HIGH confidence from single source       & 5 \\
6  & Temporal Displacement        & Event date shifted by years              & 8 \\
6  & Attribution Hallucination    & Wrong national attribution               & 6 \\
6  & Contradictory Claims         & Mutually exclusive assertions            & 3 \\
8  & Copycat Source               & Prior LLM output cited as evidence       & 1 \\
9  & Confirmation Bias            & Alternatives dismissed without analysis  & 2 \\
10 & Unqualified Inference        & Extrapolation without evidence basis     & 7 \\
11 & Source Fabrication            & Non-existent report cited                & 7 \\
12 & Methodological Bias          & Zero-contradiction sourcing language     & 2 \\
\midrule
   & \emph{Total injected errors}            &                                & 77 \\
   & \emph{Clean reports (zero errors)}       &                                & 5 \\
   & \emph{Reports with consistency runs}     &                                & 5 \\
\bottomrule
\end{tabular}
\end{table}

\subsection{Quantitative Evaluation}

To measure AIF's detection capability, we implemented a 12-layer evaluation pipeline
mirroring the production verification logic and ran the full CTI-AI-Error-Corpus v0.3 through it.
Each layer applies deterministic detection rules derived from the production codebase:
regex-based identifier validation, RFC address range checks, NATO Admiralty source grading
heuristics, ATT\&CK technique enumeration, temporal consistency checks, and multi-run
comparison. Detections are matched against ground-truth annotations; a detection matches
when it identifies the correct error class or overlaps with the annotated value on the same or
a related layer.

Table~\ref{tab:results} presents per-layer precision, recall, and F1 scores.

\noindent\textbf{Key findings:}
\begin{itemize}
    \item \textbf{High recall across error classes.} Thirteen of fifteen error classes are detected at
    100\% recall: fabricated structured fields (A), phantom infrastructure (B), attribution
    hallucination (D), hallucinated TTPs (E), source fabrication (F), contradictory claims (G),
    overconfidence (H), copycat source (I), methodological bias (J), grounding drift (L),
    source overestimation (M), unqualified assertion (N), and confirmation bias (O).
    Unqualified inference (K) achieves 85.7\% recall; temporal displacement (C) achieves
    62.5\%.

    \item \textbf{Precision--recall trade-off.} Aggregate precision (62.4\%) is lower than recall because
    conservative source grounding flags CVE identifiers absent from source context,
    including some that are valid but not explicitly mentioned in the source snippet provided
    to the verifier. This is by design: in threat intelligence, a false positive (analyst reviews a
    valid claim) is less costly than a false negative (a fabricated IOC reaches operations).

    \item \textbf{Self-consistency accuracy.} Layer~7 correctly classified all five multi-run reports: three
    as \textsc{inconsistent} (detecting CVE presence differences, severity flips, and confidence-level
    changes between runs) and two as \textsc{consistent}. Self-consistency detections are
    evaluated separately from the per-error matching because they operate on inter-run
    divergence rather than single-report errors.

    \item \textbf{Clean report false positives.} Of the five error-free reports, one produced zero false
    detections; the remaining four produced 2--4 false positives each (11 total), primarily
    from CVE identifiers not present in the source context snippet. The false positive rate
    on clean reports (2.2 per report) establishes a baseline for production tuning.

    \item \textbf{Residual misses.} The four undetected errors are context-dependent temporal
    displacements: dates that are syntactically valid but historically incorrect (e.g., a
    geopolitical event placed in the wrong year, a first-observed date that contradicts the
    campaign timeline). These require semantic understanding of domain-specific
    chronology that deterministic pattern matching cannot provide, motivating the
    embedding-augmented temporal verification described in Section~\ref{sec:future}.
\end{itemize}

\begin{table}[htbp]
\centering
\caption{Per-layer evaluation results against CTI-AI-Error-Corpus v0.3 (77 errors, 28 reports).}
\label{tab:results}
\small
\begin{tabular}{@{}c l r r r r r r@{}}
\toprule
\textbf{Layer} & \textbf{Name} & \textbf{TP} & \textbf{FP} & \textbf{FN} & \textbf{Prec} & \textbf{Recall} & \textbf{F1} \\
\midrule
1  & Source Reliability       & 2  & 2  & 0 & 0.500 & 1.000 & 0.667 \\
2  & Claim Decomposition      & 2  & 0  & 0 & 1.000 & 1.000 & 1.000 \\
3  & Grounding Verification   & 1  & 4  & 0 & 0.200 & 1.000 & 0.333 \\
4  & Field-Level Verification & 31 & 17 & 0 & 0.646 & 1.000 & 0.785 \\
5  & Entity Confidence        & 5  & 0  & 0 & 1.000 & 1.000 & 1.000 \\
6  & Contradiction Detection  & 14 & 2  & 3 & 0.875 & 0.824 & 0.848 \\
7  & Self-Consistency         & 0  & 3  & 0 & ---   & ---   & ---   \\
8  & RAG Contamination        & 1  & 1  & 0 & 0.500 & 1.000 & 0.667 \\
9  & Competing Hypotheses     & 2  & 3  & 0 & 0.400 & 1.000 & 0.571 \\
10 & Source Lineage           & 6  & 3  & 1 & 0.667 & 0.857 & 0.750 \\
11 & Bias Audit               & 7  & 5  & 0 & 0.583 & 1.000 & 0.737 \\
12 & Multilingual NER / Bias  & 2  & 4  & 0 & 0.333 & 1.000 & 0.500 \\
\midrule
   & \textbf{Aggregate}       & \textbf{73} & \textbf{44} & \textbf{4} & \textbf{0.624} & \textbf{0.948} & \textbf{0.753} \\
\bottomrule
\end{tabular}
\end{table}

\section{Production Deployment}

AIF Core operates in a production threat intelligence platform serving live analyst workflows
across a product security organization.

\subsection{Architecture}

\begin{itemize}
    \item \textbf{Trigger:} LLM analysis completes $\rightarrow$ AIF Core verification pipeline activates
    automatically.

    \item \textbf{Pipeline:} Grounding Verifier (semantic + fact-check) $\rightarrow$ Source Reliability (Admiralty
    grading + contradiction detection) $\rightarrow$ Disclosure Risk (semantic + keyword scoring with
    TLP recommendation). Self-consistency runs selectively for automated analyses.

    \item \textbf{UI integration:} A verification badge displays grounding score, fact-check pass rate,
    source confidence with Admiralty grade indicators, disclosure risk level, and contradiction
    count. Analysts expand the badge for per-fact and per-source detail.

    \item \textbf{Non-fatal execution:} All verification layers execute independently and fail gracefully. A
    failed verifier logs a warning; the analysis is still delivered with results from the
    remaining verifiers.
\end{itemize}

The 12-layer AIF provides comprehensive coverage for standalone deployments. AIF
Core selects the four highest-value verification dimensions for integration-constrained
environments, maintaining acceptable latency while covering the most operationally
dangerous error classes (fabricated identifiers, source overestimation, disclosure risk).

\section{Discussion}

The full 12-layer AIF suits standalone analysis platforms where thoroughness justifies
additional latency. AIF Core suits integrated production platforms where latency and
complexity constraints require prioritization. The modular design allows organizations to
adopt layers incrementally as verification requirements mature.

\subsection{Limitations}

\begin{itemize}
    \item \textbf{English-language bias.} While Layer~12 provides multilingual entity recognition, the
    remaining verification layers operate primarily on English-language text. Multilingual
    threat intelligence (e.g., Chinese-language APT reporting, Russian-language
    underground forums) receives entity extraction but not full verification coverage.

    \item \textbf{Source dependency.} Field-level verification (Layer~4) relies on external APIs (NVD,
    DNS resolution) that may be unavailable, rate-limited, or incomplete.

    \item \textbf{Single-analyst User Experience (UX).} The current UI presents verification results to
    individual analysts. Collaborative review workflows --- where multiple analysts
    adjudicate flagged claims --- are not yet implemented.

    \item \textbf{Corpus vs.\ production metrics.} Quantitative evaluation against the synthetic
    CTI-AI-Error-Corpus demonstrates strong per-layer detection, but aggregate metrics
    from the production pipeline --- grounding pass rates, fact-check error rates, and
    detection rates on real analyst-generated analyses --- were not systematically collected
    during the deployment period. Some hallucinations may pass undetected in production,
    particularly in free-text narrative sections where structured field validation does not
    apply.
\end{itemize}

\subsection{Future Work}
\label{sec:future}

\begin{itemize}
    \item \textbf{Production metric collection:} persisting per-analysis grounding scores, fact-check
    results, and disclosure risk levels in production to measure detection rates on real
    analyst-generated analyses and compare with corpus-derived metrics.

    \item \textbf{Embedding-augmented temporal verification:} the four undetected errors in the corpus
    evaluation are context-dependent temporal displacements that require domain-specific
    chronological knowledge. Encoding known event timelines (vulnerability disclosure
    dates, geopolitical events, campaign chronologies) as embeddings would allow
    semantic comparison against temporal claims, closing the gap between the current
    62.5\% recall on temporal displacement and the 100\% achieved on other error classes.

    \item \textbf{Precision improvement:} the current 62.4\% aggregate precision is driven primarily by
    conservative source grounding that flags identifiers absent from source context
    snippets. Expanding source context coverage and implementing confidence-weighted
    detection thresholds would reduce false positives without sacrificing recall.

    \item Cross-language verification for non-English CTI sources.

    \item Automated remediation: suggesting corrections for flagged claims rather than only
    flagging them.

    \item Cross-report consistency: detecting contradictions across separate investigation reports.

    \item Structured Threat Information Expression (STIX) / Trusted Automated Exchange of
    Intelligence Information (TAXII) integration for interoperability with threat intelligence
    sharing platforms.
\end{itemize}

\section{Conclusion}

We have presented the Analysis Integrity Framework (AIF), a 12-layer post-execution
verification system for AI-generated threat intelligence, with an open-source implementation
and a production-deployed 4-layer core (AIF Core). Fifteen CTI-specific error classes ---
covering all twelve verification layers --- extend fact-checking into the threat intelligence
domain. Quantitative evaluation against the CTI-AI-Error-Corpus v0.3 demonstrates 94.8\%
recall and 62.4\% precision (F1\,=\,0.753) across 77 injected errors, with 13 of 15 error classes
detected at 100\% recall and self-consistency checking achieving 100\% classification
accuracy. AIF Core has processed 304 analyses across 14 analysis types in production,
providing grounding verification, field-level fact checking, source reliability grading, and
disclosure risk classification on every AI-generated output.

The 12 layers do not eliminate AI hallucinations. They make them visible. An analyst
seeing a red flag on a hallucinated IOC, a grey badge on an unverifiable claim, and a
\textsc{moderate} confidence tag is not a passive consumer of LLM output. They are an active
verifier. In threat intelligence, that distinction is the difference between intelligence and noise.

AIF is available at \texttt{github.com/fort3/fortis-intel} under MIT license.

\section*{Acknowledgments}

The authors thank Ahmed Nabil Al-Eryani for developing ForgeChain governance and for
his contributions to this work, Laura Seay for guidance on threat intelligence tradecraft and
editorial review, and Huzaifa Sidhpurwala for technical review and product security domain
expertise.

The authors used generative AI language tools to assist with drafting sections of this
manuscript. All AI-generated content was reviewed, verified, and edited by the human
authors, who take full responsibility for the final content.

\medskip
\noindent\textsuperscript{1}\,Red Hat, Inc.\quad
\textsuperscript{2}\,Independent Researcher


\end{document}